\pdfoutput=1
\documentclass[11pt,a4paper]{article}

\usepackage[margin=1in]{geometry}
\usepackage{amsmath,amssymb,amsthm,mathtools}
\usepackage{microtype}
\usepackage{booktabs,array}
\usepackage{graphicx}
\usepackage{subcaption}
\usepackage{braket}
\usepackage[section]{placeins}
\usepackage{authblk}

\usepackage{xcolor}
\usepackage[colorlinks=true,linkcolor=blue!60!black,citecolor=blue!60!black,urlcolor=blue!60!black]{hyperref}
\hypersetup{
  hypertexnames=false,
  pdftitle={Exact finite affine dynamics of reversible binary brickwork cellular automata},
  pdfauthor={Serkan Sirt, Gerhard G. Fischer, Mustafa Arikan},
  pdfkeywords={cellular automata, reversible brickworks, affine dynamics}
}

\newtheorem{theorem}{Theorem}[section]
\newtheorem{proposition}[theorem]{Proposition}

\newtheorem{definition}[theorem]{Definition}

\newtheorem{lemma}[theorem]{Lemma}

\newcommand{\F}{\mathbb{F}}

\newcommand{\AGL}{\mathrm{AGL}}

\title{Exact finite affine dynamics of reversible binary brickwork cellular automata}

\author[1]{Serkan Sirt\thanks{ORCID: \href{https://orcid.org/0000-0002-7709-5613}{0000-0002-7709-5613}}}
\author[2]{Gerhard G. Fischer\thanks{ORCID: \href{https://orcid.org/0000-0002-6888-9008}{0000-0002-6888-9008}}}
\author[2]{Mustafa Arikan$^*$\thanks{Corresponding author: \href{mailto:arikan@ihp-microelectronics.com}{\texttt{arikan@ihp-microelectronics.com}}; ORCID: \href{https://orcid.org/0000-0002-1487-6201}{0000-0002-1487-6201}}}

\affil[1]{Paul-Drude-Institut f\"ur Festk\"orperelektronik, Leibniz-Institut im Forschungsverbund Berlin e.V., Hausvogteiplatz 5--7, 10117 Berlin, Germany}
\affil[2]{IHP -- Leibniz Institute for High Performance Microelectronics, Im Technologiepark 25, 15236 Frankfurt (Oder), Germany}

\date{}

\begin{document}

\maketitle

\begin{abstract}
We classify the finite-ring dynamics of same-rule reversible binary brickwork cellular automata on periodic lattices of \(L=2m\) sites. The \(24\) reversible two-bit local rules form the affine group \(\AGL(2,2)\cong S_4\), and every induced brickwork map is therefore affine over \(\mathbb F_2^L\). Reflection and bit-complement conjugacies reduce the local rules to \(10\) representative classes, which organize into five global orbit families. We derive exact all-size cycle formulas for the trivial, complement, shift/shear, and translated-shear families. In particular, the translated shear is conjugate to the shear family when \(m\) is even, whereas odd \(m\) gives complemented first returns and doubled cycle lengths. For the remaining affine-conjugacy family \(\{4,9\}\), we prove conjugacy at every even ring size, derive a finite-field prime-mode reduction, and establish an exact doubling embedding that nests the dynamics at \(L=2m\) inside those at \(L=4m\). The orbit signatures determine the quasienergy multiset of the associated computational-basis permutation unitary. All symbolic maps, exact signatures, closed formulas, and conjugacy claims are checked through the validation ranges reported below.
\end{abstract}

\noindent\textbf{Keywords:} cellular automata, reversible brickworks, affine dynamics

\tableofcontents
\clearpage
\section{Introduction}
\label{sec:introduction}
Reversible cellular automata (CA) are cellular automata whose global update is bijective, so information is preserved and the dynamics can be followed in both temporal directions. Block-partitioned, or Margolus-neighborhood, constructions realize reversibility by applying disjoint local permutations in alternating parallel layers \cite{hedlund1969,bennett1973,toffoli1977,margolus1984,toffoliMargolus1987,toffoliMargolus1990,kari2005,kari2018}. On a finite lattice, every reversible update decomposes the configuration space into disjoint cycles. Phase-space structure and exact cycle enumeration therefore provide natural finite-size diagnostics, as in earlier studies of reversible cellular automata and in recent classifications of brickwork reversible dynamics \cite{takesue1989,sharipov2026}. We study the complete same-rule binary two-site family on an even periodic ring. A full time step consists of two consecutive parallel layers: the rule is first applied to all even bonds and then to all shifted odd bonds.

The same-rule restriction gives the smallest complete reversible brickwork universe with nontrivial two-layer dynamics. There are \(4!=24\) reversible local maps on the four two-bit states; allowing independent rules in the two layers would instead give \(24^2=576\) ordered pairs before symmetry reduction. The exceptional identity 
\[ 
\AGL(2,2)\cong S_4 
\] 
means that every reversible two-bit rule is affine over \(\mathbb F_2^2\). Consequently, every finite-ring brickwork update in the present family is an affine map over \(\mathbb F_2^L\). This connects the model to the algebraic theory of linear and affine finite dynamical systems, while retaining the full local rule universe rather than assuming linearity at the outset \cite{elspas1959,martinOdlyzkoWolfram1984,hernandezToledo2005,xuZou2009,weiXuZou2016}.

Under local pair reflection and bit complement, the \(24\) rules reduce to \(10\) representative classes. We distinguish equality of global affine maps, explicit affine conjugacy, and equality of orbit signatures. These relations organize the representatives into five global families. Four families admit closed all-size cycle formulas. The translated-shear family shows an exact parity split: its constant fibre kick can be removed when \(m=L/2\) is even, but produces complemented first returns when \(m\) is odd. For Classes \(4\) and \(9\), we prove an all-size affine conjugacy, reduce odd prime sublattice sizes to finite-field modes, and prove a doubling embedding for arbitrary \(m\). For each fixed composite \(m\), the remaining cycle problem is algorithmically accessible by finite linear or module-theoretic methods; what is not derived here is a compact orbit-counting formula uniform in arbitrary composite \(m\).

There is also an exact, restricted quantum interpretation. Each local affine basis permutation is a Clifford gate, and the full brickwork update defines a computational-basis-preserving Clifford permutation circuit \cite{schumacherWerner2004,grossNesmeVogtsWerner2012,schlingemannVogtsWerner2008,farrelly2020}. Every classical cycle of length \(p\) contributes the \(p\)-th roots of unity to the spectrum of the corresponding permutation unitary. Thus the orbit signatures derived below give exact finite-size quasienergy multiplicities and trace formulas. This statement concerns the permutation spectrum; operator spreading, stabilizer entanglement, and thermalization are not analyzed here. The broader context includes integrable reversible automata and dual-unitary brickwork circuits \cite{prosenMejia2016,bucaKlobasProsen2021,klobasBertiniPiroli2021,gomborPozsgay2022,bertiniKosProsen2019,bertiniKosProsen2021}.

\section{Local reversible rules and same-rule brickwork dynamics}

\subsection{Local state space and reversible rules}

\begin{definition}
The local two-bit state space is
\[
  S_2 = \{00,\,01,\,10,\,11\} \cong \F_2^2.
\]
We write a local state as a column vector
\[
  u = \begin{pmatrix} a \\ b \end{pmatrix}, \quad a, b \in \F_2.
\]
\end{definition}

\begin{definition}
A \emph{reversible local rule} is a bijection $g\colon S_2 \to S_2$.
\end{definition}

A reversible local rule is therefore simply a permutation of the four elements of \(S_2\).
Thus the local reversible rule set has cardinality
\[
|{\rm Bij}(S_2)| = 4! = 24,
\]
which is the two-bit instance of the standard reversible block or partitioned cellular-automaton
construction~\cite{margolus1984,toffoliMargolus1987}.  While this local enumeration is elementary, the core problem is understanding how the 24 local reversible blocks organize into finite-ring global dynamics under alternating even-odd block update.

\subsection{Affine form of the local rule universe}

We use the notation \(\mathbb F_2=\{0,1\}\) for the field with two elements,
where addition is modulo two. Thus \(\mathbb F_2^2\) is the two-dimensional
binary vector space whose four elements are the local two-bit states
\(00,01,10,11\). The group \(GL(2,2)\) denotes the invertible \(2\times2\)
matrices over \(\mathbb F_2\). By an affine map on \(\mathbb F_2^2\), we mean a
map with an invertible linear part followed by a constant translation.

\begin{proposition}
\label{prop:reversible-affine-maps}
Every reversible two-bit local rule is uniquely representable as an affine map
\[
u\mapsto Mu+c,
\qquad M\in GL(2,2),\quad c\in \mathbb F_2^2.
\]
Conversely, every such affine map is a reversible local rule.
\end{proposition}

\begin{proof}
This is the standard identification of the affine group on the binary affine
plane with the full permutation group on its four points,
\[
\AGL(2,2)\cong S_4 .
\]
Equivalently, using the standard order formula for finite general linear and
affine groups~\cite{lidlNiederreiter1997},
\[
|AGL(2,2)|=|GL(2,2)|\,|\mathbb F_2^2|
=(2^2-1)(2^2-2)\cdot 2^2
=6\cdot 4=24.
\]
Since every affine map with an invertible linear part is bijective, and there are exactly \(4!\) permutations of the four local states, these affine maps exhaust the set of reversible local rules.
\end{proof}

While this isomorphism in Proposition~\ref{prop:reversible-affine-maps} is well established in the literature, its physical consequence here is significant: because every possible two-bit reversible gate is affine over \(\mathbb F_2\), the full macroscopic alternating block update is an exact finite affine Floquet map on \(\mathbb F_2^L\), rather than an intractable arbitrary permutation. Therefore exact orbit sectors, quasienergy spectra, and conjugacy relations become analytically accessible as stated in the Introduction.

\subsection{Same-rule brickwork cellular automaton}

Fix an even ring size \(L=2m\). A configuration is a binary vector
\[
x=(x_1,\ldots,x_L)\in \mathbb F_2^L .
\]
Given a reversible local rule \(g\), we denote by \(E_g^{(L)}\) the parallel update
that applies \(g\) to the even partition
\[
(1,2),(3,4),\ldots,(L-1,L),
\]
and by \(O_g^{(L)}\) the parallel update that applies the same rule \(g\) to the
shifted partition
\[
(2,3),(4,5),\ldots,(L,1).
\]

\begin{definition}
The same-rule brickwork cellular automaton generated by \(g\) is the finite-ring
map
\[
T_g^{(L)}:=O_g^{(L)}E_g^{(L)} .
\]
Equivalently, one full time step consists of the even-bond substep followed by
the shifted odd-bond substep.
\end{definition}

Since each layer is a product of disjoint reversible two-site maps, \(T_g^{(L)}\)
is reversible. This is the finite-ring analogue of the standard block-partitioned
or Margolus-neighborhood reversible cellular-automaton construction
\cite{margolus1984,toffoliMargolus1987,toffoliMargolus1990}.

\begin{figure}[htb]
\centering
\includegraphics[width=\textwidth]{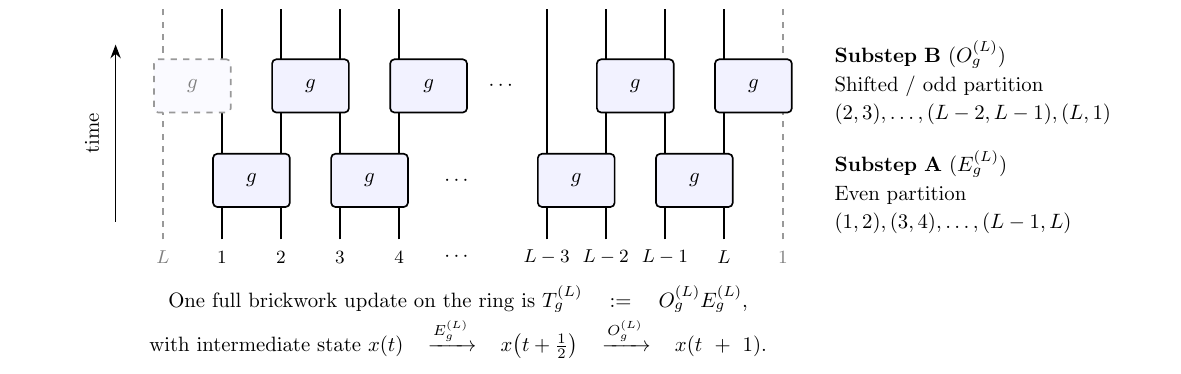}
\caption{Brickwork update on a periodic ring of even size $L$.  A full time step
consists of two staggered two-site substeps.  In Substep A, the same reversible
local rule $g$ is applied on the even partition
$(1,2),(3,4),\ldots,(L-1,L)$.  In Substep B, the same rule is applied on the
shifted partition $(2,3),(4,5),\ldots,(L,1)$.  The state
$x(t+\tfrac12)$ denotes the intermediate configuration after Substep A.}
\label{fig:brickwork-update}
\end{figure}

The order of the two substeps is a convention. In this paper, we apply the even substep first and the shifted odd substep second:

\[
T_g^{(L)}:=O_g^{(L)}E_g^{(L)},
\]
where \(E_g^{(L)}\) updates the bonds
\[
(1,2),(3,4),\ldots,(L-1,L)
\]
and \(O_g^{(L)}\) updates the shifted bonds
\[
(2,3),(4,5),\ldots,(L,1).
\]
This choice does not affect the finite-size classification.  Let $\sigma$ be the one-site cyclic shift:

\[
\sigma(x_1,x_2,\ldots,x_L)=(x_2,x_3,\ldots,x_L,x_1).
\]
Shifting the lattice by one site turns the even
partition into the odd partition; explicitly,
\[
O_g^{(L)}=\sigma E_g^{(L)}\sigma^{-1}.
\]

Therefore the reverse-order brickwork update
\[
\widetilde T_g^{(L)}:=E_g^{(L)}O_g^{(L)}
\]
is related to \(T_g^{(L)}\) by a one-site shift conjugacy,
\[
\widetilde T_g^{(L)}=\sigma T_g^{(L)}\sigma^{-1}.
\]
The two maps are generally not equal, since the even and odd layers do not necessarily commute.  However, they are the same dynamics viewed from a shifted lattice origin.  Consequently they have identical cycle decompositions, orbit signatures,
and permutation-unitary quasienergy spectra.  Fixing the convention
\(T_g^{(L)}=O_g^{(L)}E_g^{(L)}\) therefore loses no information at the level of
finite-size classification.

For any finite reversible map, the fundamental global invariant is its decomposition into disjoint cycles~\cite{martinOdlyzkoWolfram1984}.  
We use the following notation for this orbit information:

\begin{definition}
For a reversible finite map \(T\) on a finite state space, its orbit signature is
\[
\Sigma(T)=\prod_{p\ge 1}p^{N_p},
\]
where \(N_p\) denotes the number of cycles of length \(p\).
\end{definition}

This is formal cycle-type notation, not a product to be evaluated numerically. Thus \(1^4 3^1\), for example, denotes four fixed points and one 3-cycle. When no confusion arises, we use the shorthand \(\Sigma_L(g)\) for the orbit signature of \(T_g^{(L)}\)~\cite{elspas1959,stanley2011,martinOdlyzkoWolfram1984}.

\section{Local symmetry reduction: from 24 rules to 10 classes}

For the local permutation notation used in this section, we temporarily label the four two-bit states by
\[
A=00,\qquad B=01,\qquad C=10,\qquad D=11.
\]
These symbols are only labels for the four elements of the local state space. We use two obvious local relabelings:

\begin{itemize}
  \item \emph{reflection of the ordered pair,}
    \[
      S\colon (a,b) \mapsto (b,a),
    \]
    which acts as $(BC)$ on $\{A,B,C,D\}$,
  \item \emph{global bit complement},
    \[
      F\colon (a,b) \mapsto (\lnot a, \lnot b),
    \]
    which acts as $(AD)(BC)$ on $\{A,B,C,D\}$.
\end{itemize}

These act on local rules by conjugation, in the usual symbolic-dynamical sense of relabeling
local states and comparing conjugate finite maps \cite{lindMarcus1995}. Under the subgroup
\[
H=\langle S,F\rangle=\{(),(BC),(AD),(AD)(BC)\}
\]
acting on local rules by conjugation, the 24 reversible local rules split into
10 local symmetry classes.  By Burnside's orbit-counting lemma
\cite{stanley2011}, the number of classes is
\[
\frac{1}{|H|}\sum_{h\in H}|\mathrm{Fix}(h)|
=
\frac{1}{4}(24+4+4+8)=10,
\]
where \(\mathrm{Fix}(h)\) denotes the local rules left unchanged by conjugation
with \(h\).

The local symmetry reduction also preserves the finite-ring dynamics up to a
global conjugacy. Let
\[
\mathcal C_L(x)=x+\mathbf 1_L,
\qquad
\mathcal R_L(x_1,x_2,\ldots,x_L)=(x_L,x_{L-1},\ldots,x_1)
\]
denote global bit complement and spatial reflection, respectively.

\begin{proposition}[Local relabelings induce global conjugacies]
\label{prop:local-global-conjugacy}
Let \(F(a,b)=(1-a,1-b)\) and \(S(a,b)=(b,a)\). For every reversible local
rule \(g\) and every even \(L\),
\[
T_{FgF}^{(L)}=\mathcal C_L T_g^{(L)}\mathcal C_L^{-1},
\qquad
T_{SgS}^{(L)}=\mathcal R_L T_g^{(L)}\mathcal R_L^{-1}.
\]
Hence all local rules in the same \(\langle S,F\rangle\)-orbit have identical
cycle decompositions and permutation-unitary spectra.
\end{proposition}

\begin{proof}
Global complement acts independently on every site, so conjugating either
brickwork layer by \(\mathcal C_L\) replaces each local gate \(g\) by
\(FgF\). Spatial reflection maps the even matching to itself and the shifted
odd matching to itself, while reversing the order of the two sites in every
bond. Conjugating either layer by \(\mathcal R_L\) therefore replaces \(g\)
by \(SgS\). The identities follow after composing the two layers.
\end{proof}

A convenient representative set is given in Table~\ref{tab:classes}.

\begin{table}[!htbt]
\centering
\caption{Representatives of the 10 local symmetry classes.}
\label{tab:classes}
\begin{tabular}{clll}
\toprule
Class & Permutation rep. & Affine form $u \mapsto Mu \oplus c$ & Informal label \\
\midrule
1  & $()$         & $(a,b)$               & identity \\
2  & $(AD)$       & $(b \oplus 1,\, a \oplus 1)$ & swap+complement \\
3  & $(BC)$       & $(b,\, a)$            & swap \\
4  & $(CD)$       & $(a,\, a \oplus b)$   & controlled XOR \\
5  & $(AB)(CD)$   & $(a,\, b \oplus 1)$   & second-bit flip \\
6  & $(AD)(BC)$   & $(a \oplus 1,\, b \oplus 1)$ & pair complement \\
7  & $(ABD)$      & $(a \oplus b,\, a \oplus 1)$ & translated shear \\
8  & $(BCD)$      & $(a \oplus b,\, a)$   & shear \\
9  & $(ABCD)$     & $(a \oplus b,\, b \oplus 1)$ & affine-conjugacy partner \\
10 & $(ABDC)$     & $(b,\, a \oplus 1)$   & swap+flip \\
\bottomrule
\end{tabular}
\end{table}

This local symmetry reduction serves as our microscopic starting point. However, because the true dynamical object is the global finite-size map $T^{(L)}_g$, distinct local classes can, and do, collapse into identical global maps.

\section{Global affine structure and exact global collapses}

Because direct products and compositions of affine maps are affine~\cite{elspas1959,martinOdlyzkoWolfram1984,lidlNiederreiter1997}, and every reversible two-bit local rule is an affine map (Proposition~\ref{prop:reversible-affine-maps}), the global dynamics of the system are strictly constrained:

\begin{theorem}
For every even \(L\), the same-rule brickwork cellular automaton generated by a
reversible local rule is an affine map on \(\mathbb F_2^L\):
\[
T_g^{(L)}(x)=M_g^{(L)}x+d_g^{(L)}.
\]
\end{theorem}

\begin{proof}
Each local rule is affine by Proposition~\ref{prop:reversible-affine-maps}. Each brickwork layer is therefore
affine, being a direct product of local affine maps on disjoint bonds. The
composition of the two affine layers is affine.
\end{proof}

To write the resulting maps explicitly, split the chain into odd and even sublattice variables
\[
o_j=x_{2j-1},\qquad e_j=x_{2j},\qquad j=1,\ldots,m,
\]
so that
\[
o=(o_1,\ldots,o_m)^T,\qquad e=(e_1,\ldots,e_m)^T
\in \mathbb F_2^m .
\]
Here \(j\) labels the \(m=L/2\) two-site cells, while \(2j-1\) and \(2j\)
are the corresponding physical lattice sites.

Let \(C\) denote the cyclic shift on \(\mathbb F_2^m\).  That is, for any
vector \(v=(v_1,\ldots,v_m)^T\in\mathbb F_2^m\),
\[
(Cv)_j=v_{j+1},
\]
with indices understood modulo \(m\). Equivalently,
\[
Cv=(v_2,v_3,\ldots,v_m,v_1)^T,
\qquad
C^{-1}v=(v_m,v_1,\ldots,v_{m-1})^T .
\]

With this convention, the brickwork update for the pure swap rule (Class~3) is
\[
T(o,e)=(C^{-1}o,Ce),
\]
which fixes the orientation of all later formulas.

From this point on, vector and matrix additions are over $\mathbb F_2$; we
write $+$ instead of $\oplus$ in block-vector formulas.

\begin{proposition}
\label{prop:global-maps}
For the class representatives in Table~\ref{tab:classes}, the global same-rule brickwork maps are:
\begin{align*}
\text{Classes 1, 6:} & \quad T(o,e) = (o,e), \\
\text{Class 5:} & \quad T(o,e) = (o+\mathbf 1,e+\mathbf 1), \\
\text{Classes 2, 3, 10:} & \quad T(o,e) = (C^{-1}o,\, Ce), \\
\text{Class 8:} & \quad T(o,e)=\big(C^{-1}o,(I+C)o+Ce\big), \\
\text{Class 7:} & \quad T(o,e)=\big(C^{-1}o,(I+C)o+Ce+\mathbf 1\big), \\
\text{Class 4:} & \quad 
T(o,e)=\big((I+C^{-1})o+C^{-1}e,\ o+e\big), \\
\text{Class 9:} & \quad 
T(o,e)=\big(o+e+\mathbf 1,\ Co+(I+C)e+\mathbf 1\big).
\end{align*}

\end{proposition}

\begin{proof}
Let the local affine rule be written as
\[
  g(a,b)=\big(\alpha a+\beta b+r,\;\gamma a+\delta b+s\big),
\]
with all coefficients in $\mathbb F_2$.  Here $r,s\in\mathbb F_2$ are the
scalar translation components of the local affine rule.  In the sublattice
formulas below, $r\mathbf 1$ and $s\mathbf 1$ denote the corresponding constant
vectors in $\mathbb F_2^m$, obtained by multiplying the all-ones vector
$\mathbf 1$ by these scalars.
After the even layer, write the intermediate odd and even sublattice variables as
\[
  u=\alpha o+\beta e+r\mathbf 1,
  \qquad
  v=\gamma o+\delta e+s\mathbf 1.
\]
The odd layer acts on pairs $(v_j,u_{j+1})$.  With our convention
$(Cv)_j=v_{j+1}$, this gives
\[
  o'=\gamma C^{-1}v+\delta u+s\mathbf 1,
  \qquad
  e'=\alpha v+\beta C u+r\mathbf 1 .
\]
Substituting the ten representative local rules into these two equations gives
the listed global maps.  For example, Class~8 has
$g(a,b)=(a+b,a)$, so
\[
  \alpha=1,\quad \beta=1,\quad \gamma=1,\quad \delta=0,
  \quad r=s=0.
\]
Therefore
\[
  u=o+e,
  \qquad
  v=o,
\]
and hence
\[
  o'=C^{-1}o,
  \qquad
  e'=v+Cu=o+C(o+e)=(I+C)o+Ce,
\]
which gives
\[
  T_8(o,e)=\big(C^{-1}o,(I+C)o+Ce\big).
\]
The remaining entries are obtained by substituting the corresponding coefficients
\((\alpha,\beta,\gamma,\delta,r,s)\) from Table~\ref{tab:global_map_derivations} into the
same two block equations.  For completeness, the coefficient substitutions and the resulting global maps for all representative classes are collected in Appendix~\ref{app:global_map_derivations}.
\end{proof}

The formulas in Proposition~\ref{prop:global-maps} immediately reveal exact global-map coincidences for every even \(L\) for the following classes

\[
T_1^{(L)}=T_6^{(L)},\qquad
T_2^{(L)}=T_3^{(L)}=T_{10}^{(L)}
\]

This explicitly demonstrates that distinct local rules can generate identical global dynamics. Proposition~\ref{prop:global-maps} also shows that Classes 7 and 8 share the same linear part, differing only by an affine translation vector:

\[
T_7(o,e)=\big(C^{-1}o,(I+C)o+Ce+\mathbf 1\big),
\qquad
T_8(o,e)=\big(C^{-1}o,(I+C)o+Ce\big).
\]

As established by Lemma~\ref{lem:class7-first-return} and Theorem~\ref{thm:class7_parity_split}, this single constant kick to the even sublattice is the source of the parity-dependent cycle split. Finally, although the remaining rules (Classes 4 and 9) do not collapse into the same global map, they share a deeper structural equivalence: an exact affine conjugacy, which we prove in Section~\ref{sec:rich-pair}.

\section{Global orbit-family taxonomy}
\label{sec:global-taxonomy}

The 24 local reversible two-bit rules reduce to ten representative local symmetry classes under the reflection of the two-site block and global bit complement symmetries (Table~\ref{tab:classes}). These classes can be organized by several structural equivalences: local symmetry equivalence of microscopic two-site rules, equality of the induced finite-ring linear parts, equality of the induced finite-ring affine maps, affine conjugacy
of the induced global maps, and equality of orbit signatures without equality of maps (Table~\ref{tab:relation_hierarchy}).  Our focus, however, is on the global dynamical outcome of each class rather than on any single equivalence relation. Ultimately, these relations organize the ten classes into five distinct global dynamical families, as shown in Table~\ref{tab:global_families}.

\begin{table}[t]
\centering
\small
\setlength{\tabcolsep}{6pt}
\begin{tabular}{p{5.9cm} p{7.2cm} c}
\toprule
\textbf{Relation level} & \textbf{Grouping of the ten representative classes} & \textbf{Count} \\
\midrule

Representative local classes
& $\{1\},\{2\},\{3\},\{4\},\{5\},\{6\},\{7\},\{8\},\{9\},\{10\}$
& 10 \\

Exact global linear-part equality
& $\{1,5,6\},\ \{2,3,10\},\ \{7,8\},\ \{4\},\ \{9\}$
& 5 \\

Exact global affine-map equality
& $\{1,6\},\ \{2,3,10\},\ \{4\},\ \{5\},\ \{7\},\ \{8\},\ \{9\}$
& 7 \\

Established affine conjugacy, all even $L$
& $\{1,6\},\ \{2,3,10\},\ \{4,9\},\ \{5\},\ \{7\},\ \{8\}$
& 6 \\

Orbit-signature equality, all even $L$
& $\{1,6\},\ \{2,3,8,10\},\ \{4,9\},\ \{5\},\ \{7\}$
& 5 \\

Established affine conjugacy for even $m=L/2$
& $\{1,6\},\ \{2,3,10\},\ \{4,9\},\ \{7,8\},\ \{5\}$
& 5 \\

Orbit-signature equality for even $m=L/2$
& $\{1,6\},\ \{2,3,7,8,10\},\ \{4,9\},\ \{5\}$
& 4 \\

\bottomrule
\end{tabular}
\caption{Different relation levels among the ten representative local classes. Exact global
linear-part equality, exact affine-map equality, affine conjugacy, and orbit-signature equality
produce different groupings. Equal maps are included as trivial affine conjugacies in the
affine-conjugacy rows. These rows record the explicit conjugacies established here and are not intended as a separate classification of all possible affine coordinate changes. The row for exact global linear-part equality separates the homogeneous
linear backbone from affine translation terms. The last two rows record the additional even-$m$
collapse of Class~7, where the constant fibre kick is removable by a translation.}
\label{tab:relation_hierarchy}
\end{table}

\begin{table}[hbt]
\centering
\small
\setlength{\tabcolsep}{5pt}
\begin{tabular}{p{2.7cm} p{2.0cm} p{3.9cm} p{5.0cm}}
\toprule
\textbf{Global family} & \textbf{Classes} & \textbf{Relation type} & \textbf{Dynamical meaning} \\
\midrule

Trivial
& \(1,6\)
& Same global affine map
& Identity finite-ring dynamics: \(T_1^{(L)}=T_6^{(L)}=\mathrm{id}\). \\

Complement
& \(5\)
& Global affine translation
& Full bit-complement map \(x\mapsto x+\mathbf 1\); all configurations form 2-cycles. \\

Shift/shear
& \(2,3,8,10\)
& Same orbit signature for all even \(L\)
& Classes \(2,3,10\) are the same product-shift map; Class \(8\) is a distinct shear map with zero fibre holonomy, giving the same cycle decomposition. \\

Translated shear
& \(7\)
& Same linear part as Class \(8\), different affine kick
& Parity-sensitive family: translation-conjugate to Class \(8\) when \(m=L/2\) is even; complemented return and doubled cycles when \(m\) is odd. \\

Affine-conjugacy family
& \(4,9\)
& Exact affine conjugacy
& Distinct global affine maps related by \(T_9=H^{-1}T_4H\); identical orbit signatures and permutation-unitary spectra for every even \(L\). \\

\bottomrule
\end{tabular}
\caption{Global orbit-family organization of the ten representative local classes. The starting
local universe consists of \(24\) reversible two-bit rules, equivalently \(\AGL(2,2)\cong S_4\),
which reduce under reflection and bit-complement conjugacies to ten local symmetry classes.
This table groups those ten representatives by their global dynamical mechanisms rather than
by a single equivalence relation.}
\label{tab:global_families}
\end{table}

At the level of exact global-map equality, Proposition~\ref{prop:global-maps} collapses Classes $1$ and $6$ into the trivial identity map, and  Classes $2, 3$ and $10$ into a pure product shift for every even \(L\).
\[
T_1^{(L)}=T_6^{(L)},\qquad
T_2^{(L)}=T_3^{(L)}=T_{10}^{(L)}
\]

Class $8$ is a distinct global affine map from Classes $2,3$ and $10$, but its fibre shear has zero holonomy over every closed odd-sublattice orbit. As a result, it shares the same cycle decomposition as the pure shift family for every even ring size.

Class $7$ has the same linear part as Class $8$ but includes an additional constant translation. Over an odd-sublattice orbit of length $a$, its first-return map acts on the even-sublattice as 

\[
e\longmapsto C^a e+(a\bmod 2)\mathbf 1.
\]

This mechanism produces an exact parity split: when $m=L/2$ is even, Class $7$ is translation-conjugate to Class $8$; when $m$ is odd, the constant kick pairs every even-sector necklace with its complement, doubling the corresponding cycle lengths.

Finally, Classes~\(4\) and~\(9\) are distinct affine maps but are affinely
conjugate on every even ring.  Thus their orbit signatures and
permutation-unitary spectra agree exactly for every finite size. For this affine-conjugacy family, no compact orbit-counting formula uniform in arbitrary composite sublattice size is derived here; Section~\ref{sec:composite-rich-pair} states the exact reduction and the remaining limitation.

\FloatBarrier

\subsection{Permutation-unitary interpretation}
\label{subsec:permutation-unitary}

Every finite reversible map in our atlas naturally defines a unitary operator
on the configuration Hilbert space. More specifically, an affine Boolean
basis permutation normalizes the Pauli group: its linear part can be generated
by CNOT and SWAP operations, while its translation is generated by Pauli
\(X\) operations. The resulting brickwork unitary is therefore a
computational-basis-preserving Clifford permutation circuit
\cite{schlingemannVogtsWerner2008}, namely
\[
  \mathcal H_L=(\mathbb C^2)^{\otimes L},
  \qquad
  U_g^{(L)}\ket{x}=\ket{T_g^{(L)}x}.
\]
Write \(T=T_g^{(L)}\) in this subsection. The classical cycle decomposition
immediately provides a spectral decomposition. If a configuration \(x\) lies
on a cycle of length \(p\),
\[
  x,\;T x,\;\ldots,\;T^{p-1}x,
\]
then the basis states
\[
  \ket{x},\;\ket{T x},\;\ldots,\;\ket{T^{p-1}x}
\]
span a \(p\)-dimensional invariant sector of the permutation unitary. The
Fourier modes around this cycle yield the eigenvalues
\[
  \exp(2\pi \mathrm{i} k/p),
  \qquad k=0,1,\ldots,p-1.
\]

Consequently, the orbit signature
\[
  \Sigma_L(g)=\prod_{p\ge1}p^{N_p}
\]
corresponds to the complete quasienergy spectrum of \(U_g^{(L)}\), with each
length-\(p\) cycle contributing exactly one copy of the \(p\)-th roots of
unity. Equivalently, the same orbit data determine all finite-time traces:
\[
  \operatorname{Tr}\!\left((U_g^{(L)})^n\right)
  =
  \#\operatorname{Fix}\!\left((T_g^{(L)})^n\right).
\]
Thus the exact orbit formulas derived below give exact, all-size quasienergy
multiplicity and trace formulas for the finite permutation dynamics.

The full cycle partition also gives a direct long-time readout for observables
diagonal in the computational basis. If
\[
  A_f=\sum_x f(x)\ket{x}\!\bra{x}
\]
and the initial state is the basis state \(\ket{x}\), then the time-averaged
expectation value is the classical orbit average
\[
  \overline{\langle A_f\rangle}_{x}
  =
  \lim_{N\to\infty}\frac{1}{N}\sum_{t=0}^{N-1} f(T^t x)
  =
  \frac{1}{p}\sum_{y\in\mathcal C_T(x)} f(y),
\]
where \(\mathcal C_T(x)\) is the length-\(p\) cycle containing \(x\). Hence
the cycle decomposition gives exact long-time averages for such diagonal
observables once the relevant orbit representatives are known. The orbit
signatures used in this paper are sufficient for spectra and trace data;
observable-specific averages additionally require the configurations within
each cycle.

\paragraph{Worked finite-spectrum example.}
Using the solved-sector formulas derived below, consider \(L=10\), so
\(m=5\). The shift/shear family has
\[
\Sigma_{10}(2)=\Sigma_{10}(3)=\Sigma_{10}(8)=\Sigma_{10}(10)
=
1^4\,5^{204},
\]
whereas the odd-\(m\) Class-7 formula gives
\[
\Sigma_{10}(7)=2^2\,10^{102}.
\]
Here \(1^4\,5^{204}\) means four fixed points and 204 cycles of length \(5\),
while \(2^2\,10^{102}\) means two cycles of length \(2\) and 102 cycles of
length \(10\). Thus the Class-7 parity obstruction replaces the nontrivial
fifth-root sectors of the product-shift family by tenth-root sectors. For the
corresponding permutation unitary \(U_7^{(10)}\), the quasienergy
multiplicities are
\[
\operatorname{mult}(1)=104,\qquad
\operatorname{mult}(-1)=104,
\]
and
\[
\operatorname{mult}\!\left(e^{2\pi \mathrm{i} k/10}\right)=102,
\qquad
k=1,2,3,4,6,7,8,9.
\]
Equivalently,
\[
\operatorname{Tr}\!\left((U_7^{(10)})^n\right)
=
\#\operatorname{Fix}\!\left((T_7^{(10)})^n\right)
=
\begin{cases}
1024, & 10\mid n,\\
4, & 2\mid n\ \text{but}\ 10\nmid n,\\
0, & n\ \text{odd}.
\end{cases}
\]
This illustrates how the finite orbit formulas translate directly into
quasienergy multiplicities and exact finite-time trace data.

\section{Exact solved sectors}
\label{sec:exact_solved_sectors}

We now derive exact, closed-form orbit signatures for all lattice sizes for the four solvable families: the trivial family \(\{1,6\}\), the complement family \(\{5\}\), the shift/shear family \(\{2,3,8,10\}\), and the translated-shear family \(\{7\}\).

\subsection{Trivial and complement families}

For Classes~\(1\) and~\(6\), the global map is the identity. Every
configuration is therefore a fixed point with:

\[
\Sigma_L(1)=\Sigma_L(6)=1^{2^L}.
\]

Class~\(5\) is the full bit-complement map,

\[
x\mapsto x+\mathbf 1.
\]

Since no binary configuration is equal to its complement, the \(2^L\) configurations split into \(2^{L-1}\) two-cycles:

\[
\Sigma_L(5)=2^{2^{L-1}}.
\]

\subsection{The pure product shift}

Classes $2,3,10$ induce the same global map:

\[
T(o,e)=(C^{-1}o,Ce).
\]

The odd- and even-sublattices therefore shift independently in opposite directions. The number of binary necklaces of exact period \(d\) is given by the standard primitive-necklace count obtained via Möbius inversion~\cite{stanley2011}:

\[
\nu_d=\frac{1}{d}\sum_{r|d}\mu(r)\,2^{d/r}.
\]

Because these product-shift classes decouple the dynamics into the direct product of two independent cyclic shifts, the total orbit count follows directly from combining the primitive-necklace count with the elementary cycle-product rule.

\begin{proposition}[Product-shift necklace formula]
\label{prop:product-shift}
For Classes $2,3,10$, the number of global cycles of length $n$ at
$L=2m$ is
\[
N_n(m)=
\sum_{\substack{a,b\mid m\\ \operatorname{lcm}(a,b)=n}}
\nu_a\nu_b\,\gcd(a,b).
\]
\end{proposition}

\begin{proof}
A binary necklace of exact period $a$ on the odd sublattice and a binary
necklace of exact period $b$ on the even sublattice generate a product orbit.
The combined orbit length is
\[
\operatorname{lcm}(a,b).
\]
For each pair of component cycles, the product cycle decomposes into
\[
\gcd(a,b)
\]
cycles of this length.  Summing over all exact periods $a,b\mid m$ gives the
formula.
\end{proof}

\subsection{Class 8: zero fibre holonomy}

\begin{figure}[t]
    \centering
    \begin{subfigure}[b]{0.42\textwidth}
        \centering
        \includegraphics[width=\linewidth]{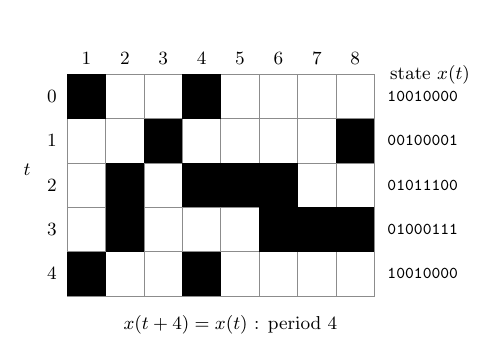}
        \caption*{\textbf{(a)}}
    \end{subfigure}
    \hfill
    \begin{subfigure}[b]{0.572\textwidth}
        \centering
        \includegraphics[width=\linewidth]{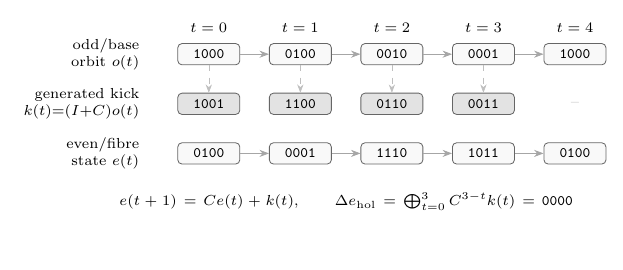}
        \caption*{\textbf{(b)}}
    \end{subfigure}
    \caption{
    Class-8 zero-holonomy mechanism. \textbf{(a)} Spacetime orbit for \(L=8\) and \(x(0)=10010000\). \textbf{(b)} Base--kick--fibre decomposition of the same orbit, with \(k(t)=(I+C)o(t)\) and \(e(t+1)=Ce(t)+k(t)\). The transported kick cancels over one closed base orbit and the fibre returns to its initial state.
    }
    \label{fig:class8-mechanism}
\end{figure}

Class $8$ has the global affine form
\[
T_8(o,e)=\big(C^{-1}o,\;Ce+(I+C)o\big).
\]

While this is not equal to the pure product shift as a global map, its shear term produces zero holonomy over any closed odd-sublattice orbit.

\begin{lemma}[Zero holonomy]
\label{lem:zero-holonomy}
Let $o\in \mathbb F_2^m$ have exact period $a$ under $C$, so $C^a o=o$.
Then the accumulated Class-$8$ shear over one return of the $o$-coordinate is
zero:
\[
(I+C)\sum_{t=0}^{a-1}C^{a-1-2t}o=0.
\]
\end{lemma}

\begin{proof}
Iterating Class $8$ gives
\[
o_t=C^{-t}o,
\]
and
\[
e_t
=
C^t e
+
(I+C)\sum_{s=0}^{t-1}C^{t-1-2s}o.
\]
Set $t=a$.

If $a$ is even, the exponents
\[
a-1,\ a-3,\ \dots,\ 1-a
\]
fall into two identical collections modulo $a$.  Since the calculation is over
$\mathbb F_2$, the two copies cancel.

If $a$ is odd, the step size $2$ is invertible modulo $a$, so the same
exponents run through all residue classes modulo $a$.  Thus
\[
\sum_{t=0}^{a-1}C^{a-1-2t}o
\]
is $C$-invariant.  Applying $I+C$ to a $C$-invariant vector gives zero over
$\mathbb F_2$.
\end{proof}

\begin{theorem}[Shift/shear orbit equivalence]
\label{thm:shift-shear}
For every $L=2m$,
\[
\Sigma_{2m}(8)=\Sigma_{2m}(2)=\Sigma_{2m}(3)=\Sigma_{2m}(10).
\]
Equivalently, Classes $2,3,8,10$ all have cycle counts
\[
N_n(m)=
\sum_{\substack{a,b\mid m\\ \operatorname{lcm}(a,b)=n}}
\nu_a\nu_b\,\gcd(a,b).
\]
\end{theorem}

\begin{proof}
Over an odd-sublattice orbit of length $a$, the first return of Class $8$ to
the same base point is
\[
e\longmapsto C^a e,
\]
because the shear holonomy vanishes by the previous lemma.  This is exactly
the same fibre first-return map as for the pure product shift.  Therefore the
same product-necklace counting argument applies.
\end{proof}

\subsection{Class 7: complemented first return}

The Class-$7$ global affine form differs from that of Class $8$ only by the constant forcing $\mathbf 1$ in the even-sublattice coordinate:

\[
T_7(o,e)=\big(C^{-1}o,\;Ce+(I+C)o+\mathbf 1\big).
\]

\begin{figure}[htb]
    \centering
    \includegraphics[width=0.6\textwidth]{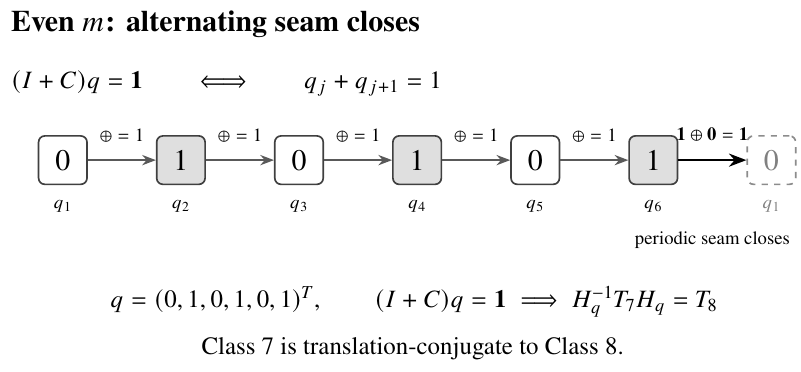}\\[1.5em]
    \includegraphics[width=0.6\textwidth]{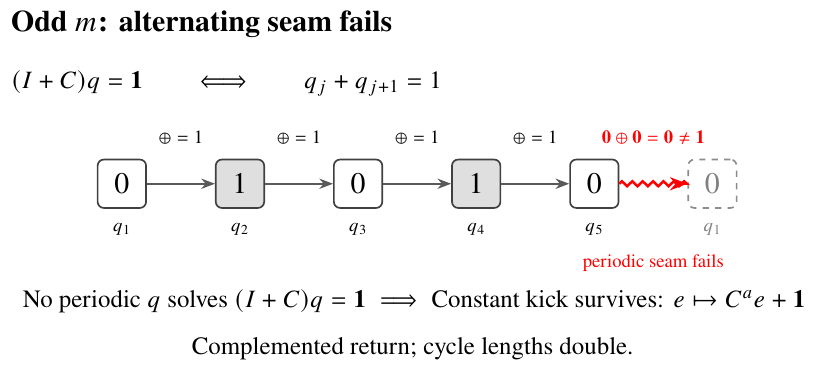}
    \caption{Cyclic parity obstruction underlying the Class 7 split. \textbf{(a)} For even $m=6$, the alternating assignment $q = (0,1,0,1,0,1)^T$ satisfies $q_j + q_{j+1} = 1$ on every cyclic bond, including the final seam $q_6 + q_1 = 1$. Hence $(I+C)q = \mathbf{1}$, so the Class-7 constant fibre kick is removed by translation and $H_q^{-1}T_7H_q = T_8$. \textbf{(b)} For odd $m=5$, the alternating pattern required by $q_j + q_{j+1} = 1$ fails at the periodic seam ($0 \oplus 0 = 0 \neq 1$). The parity obstruction is equivalently $\bigoplus_j (q_j+q_{j+1}) = 0$ while $\bigoplus_j 1 = 1 \pmod 2$ for odd $m$. Because no periodic auxiliary pattern $q$ solves $(I+C)q = \mathbf{1}$, the Class-7 constant fibre kick cannot be removed by a translation $H_q$. The surviving kick produces a complemented first return $e \mapsto C^a e + \mathbf{1}$, doubling the cycle lengths.}
    \label{fig:parity_obstruction}
\end{figure}

\begin{lemma}[Complemented first return]
\label{lem:class7-first-return}
Let $o$ have period $a$ under $C$.  The first return of Class $7$ over this
$o$-orbit acts on the even sublattice by
\[
e\longmapsto C^a e+(a\bmod 2)\mathbf 1.
\]
\end{lemma}

\begin{proof}
The shear contribution is the same as in Class $8$ and vanishes over one
closed $o$-orbit.  The only additional contribution is the constant forcing
$\mathbf 1$ added once per step.  After $a$ steps this contributes
\[
a\,\mathbf 1=(a\bmod 2)\mathbf 1
\]
over $\mathbb F_2$.
\end{proof}

\begin{theorem}[Class-7 parity split]
\label{thm:class7_parity_split}
Let \(L=2m\).  Class~\(7\) has the following parity-dependent orbit structure.

\begin{enumerate}
\item[(i)] If \(m\) is even, then Class~\(7\) is translation-conjugate to
Class~\(8\).  Consequently
\[
\Sigma_{2m}(7)=\Sigma_{2m}(8)=\Sigma_{2m}(2).
\]

\item[(ii)] If \(m\) is odd, then Class~\(7\) has no odd-length cycles.  Its
cycle counts are
\[
N^{(7)}_{2n}(m)
=
\frac{1}{2}
\sum_{\substack{a,b\mid m\\ \operatorname{lcm}(a,b)=n}}
\nu_a\nu_b\,\gcd(a,b),
\]
and
\[
N^{(7)}_{\ell}(m)=0
\qquad\text{for odd } \ell .
\]
\end{enumerate}
\end{theorem}

\begin{proof}
Class~\(7\) differs from Class~\(8\) only by the constant fibre kick:
\[
T_8(o,e)=\big(C^{-1}o,(I+C)o+Ce\big),
\]
whereas
\[
T_7(o,e)=\big(C^{-1}o,(I+C)o+Ce+\mathbf 1\big).
\]

First suppose that \(m\) is even.  Consider the fibre translation
\[
H_q(o,e)=(o,e+q).
\]
Since \(H_q^{-1}=H_q\) over \(\mathbb F_2\), direct substitution gives
\[
H_q^{-1}T_7H_q(o,e)
=
\big(C^{-1}o,(I+C)o+Ce+(I+C)q+\mathbf 1\big).
\]
Thus \(H_q^{-1}T_7H_q=T_8\) exactly when
\[
(I+C)q=\mathbf 1.
\]
In coordinates this condition is
\[
q_j+q_{j+1}=1
\]
on the cyclic sublattice of length \(m\).  When \(m\) is even, the alternating
solution
\[
q=(0,1,0,1,\ldots,0,1)^T
\]
closes periodically.  Hence Class~\(7\) is translation-conjugate to Class~\(8\),
and therefore has the same orbit signature.  By Theorem~\ref{thm:shift-shear},
this is also the product-shift signature.

Now suppose that \(m\) is odd.  Then every divisor \(a\mid m\) is odd.  By
Lemma~\ref{lem:class7-first-return}, over an odd-sublattice orbit of
period \(a\), the first return acts on the even sublattice as
\[
e\longmapsto C^a e+\mathbf 1 .
\]
Thus each first return shifts the even pattern and complements it.

A binary necklace of odd period cannot be a shift of its own complement.  Indeed,
if \(C^r e=e+\mathbf 1\) for some \(r\), then applying the relation twice gives
\[
C^{2r}e=e.
\]
Let \(b\) be the exact period of \(e\). Because \(b\mid m\) and \(m\) is odd, \(b\) is odd. The relation \(C^{2r}e=e\) gives
\(b\mid 2r\). Since \(\gcd(b,2)=1\), we have \(b\mid r\) and hence
\(C^r e=e\). This would force \(e=e+\mathbf 1\), impossible.  Hence the complement operation pairs each
even-sublattice necklace with a distinct complementary necklace.

Therefore, relative to the product-shift count, every cycle is doubled in
length and the number of cycles is halved.  The product-shift formula gives
\[
\sum_{\substack{a,b\mid m\\ \operatorname{lcm}(a,b)=n}}
\nu_a\nu_b\,\gcd(a,b)
\]
cycles of length \(n\).  For Class~\(7\) with \(m\) odd, these become half as
many cycles of length \(2n\).  This gives
\[
N^{(7)}_{2n}(m)
=
\frac{1}{2}
\sum_{\substack{a,b\mid m\\ \operatorname{lcm}(a,b)=n}}
\nu_a\nu_b\,\gcd(a,b),
\]
and no odd-length cycles occur.
\end{proof}

As a useful explicit application, when \(m=p\) is an odd prime, the product-shift formula for Classes~2, 3, 8 and 10 reduces to

\[
\Sigma_{2p}(2)=\Sigma_{2p}(3)=\Sigma_{2p}(8)=\Sigma_{2p}(10)
=
1^4\,p^{(4^p-4)/p}.
\]

For Class~7, the odd-\(m\) complemented-return formula gives

\[
\Sigma_{2p}(7)
=
2^2\,(2p)^{(4^p-4)/(2p)}.
\]

These prime formulas are therefore not separate finite-prime observations; they are just the \(m=p\) specialization of the all-\(m\) formulas above.

\FloatBarrier

\section{The affine-conjugacy family \texorpdfstring{$\{4,9\}$}{\{4,9\}}}
\label{sec:rich-pair}

While Classes $4$ and $9$ are distinct in terms of their explicit global affine maps, they are affinely conjugate on every even ring.

\subsection{Exact affine conjugacy}

The global affine maps for Classes $4$ and $9$ are:

\[
T_4(o,e)=\big((I+C^{-1})o+C^{-1}e,\;o+e\big).
\]

\[
T_9(o,e)=\big(o+e+\mathbf 1,\;Co+(I+C)e+\mathbf 1\big).
\]

Let $R$ be the reversal permutation on $\mathbb F_2^m$, defined explicitly by

\[
  (Rv)_j=v_{m+1-j},
\]

with indices understood modulo $m$.  Then $R^2=I$ and

\[
  RCR=C^{-1}.
\]

We define the affine map

\[
H(o,e)=(Re+\mathbf 1,Ro).
\]

\begin{theorem}[Affine conjugacy of Classes $4$ and $9$]
\label{thm:class49-conjugacy}
For every even ring size $L=2m$,
\[
T_9=H^{-1}T_4H.
\]
Therefore their cycle decompositions, orbit signatures, and permutation-unitary
spectra agree for every even $L$.
\end{theorem}

\begin{proof}
The inverse map is
\[
H^{-1}(o,e)=(Re,Ro+\mathbf 1).
\]
Starting from $H(o,e)=(Re+\mathbf 1,Ro)$ and applying $T_4$ gives
\[
T_4H(o,e)
=
\big((I+C^{-1})(Re+\mathbf 1)+C^{-1}Ro,\;Re+\mathbf 1+Ro\big).
\]
Since
\[
(I+C^{-1})\mathbf 1=0,
\]
and since $R^2=I$ together with $RCR=C^{-1}$ implies
\[
RC=C^{-1}R,
\qquad
C^{-1}R=RC,
\]
the first component becomes
\[
R\big((I+C)e+Co\big).
\]
Applying $H^{-1}$ then gives
\[
H^{-1}T_4H(o,e)
=
\big(o+e+\mathbf 1,\;Co+(I+C)e+\mathbf 1\big)
=
T_9(o,e).
\]
\end{proof}

\begin{figure}[htbp]
    \centering
    \includegraphics[width=0.8\textwidth]{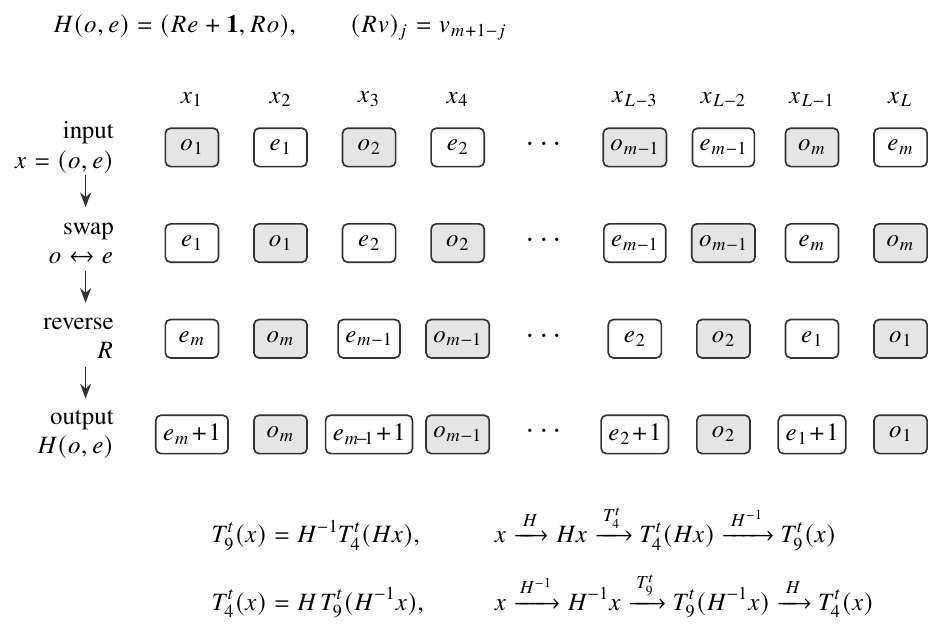}
    \caption{
        Affine conjugacy map between Classes 4 and 9. Writing
        \(x=(o_1,e_1,o_2,e_2,\ldots,o_m,e_m)\), with
        \(o_j=x_{2j-1}\) and \(e_j=x_{2j}\), the map
        \(H(o,e)=(Re+\mathbf 1,Ro)\) swaps the sublattice blocks, reverses their
        order, and adds \(\mathbf 1\) to the block inherited from the original even
        sublattice. The trajectory identities at the bottom show explicitly how
        Class-4 and Class-9 evolutions are converted into one another, preserving
        cycle lengths and orbit signatures.
    }
    \label{fig:affine_conjugacy}
\end{figure}

\noindent Figure \ref{fig:affine_conjugacy} visualizes the affine map between Class 4 and 9.

\subsection{Prime-sublattice finite-field reduction}

For lattice sizes \(L=2p\) with \(p\) odd prime, it is enough to analyze
Class \(4\), since Class \(9\) has the same finite-size cycle structure by the
affine conjugacy \(T_9=H^{-1}T_4H\). We now explain how the finite-field
mode reduction used for this pair is obtained.

Represent a sublattice configuration
\[
v=(v_1,\ldots,v_p)\in\mathbb F_2^p
\]
by the polynomial
\[
v(z)=v_1+v_2z+\cdots+v_pz^{p-1}
\]
in the quotient ring
\[
R_p=\mathbb F_2[z]/(z^p-1).
\]
This polynomial/circulant representation and the finite-field factorization used below are standard tools in algebraic cellular automata and finite-field theory
\cite{martinOdlyzkoWolfram1984,lidlNiederreiter1997}.
With our convention for the cyclic shift, multiplication by \(z\) represents
the operator \(C^{-1}\) on the sublattice. Therefore the Class-4 global map
\[
T_4(o,e)=\big((I+C^{-1})o+C^{-1}e,\;o+e\big)
\]
is represented over \(R_p\) by
\[
\binom{o'}{e'}
=
M_4(z)\binom{o}{e},
\qquad
M_4(z)=
\begin{pmatrix}
1+z & z\\
1 & 1
\end{pmatrix}.
\]

For \(p\) odd prime, the factorization
\[
z^p-1=(z-1)\Phi_p(z)
\]
separates the constant mode \(z=1\) from the nonconstant modes associated
with irreducible factors of the cyclotomic polynomial \(\Phi_p(z)\) over
\(\mathbb F_2\). Equivalently, each root \(\lambda\) of \(z^p-1\) gives a
two-dimensional mode map
\[
M_4(\lambda)=
\begin{pmatrix}
1+\lambda & \lambda\\
1 & 1
\end{pmatrix}.
\]
The characteristic polynomial of this mode map is
\[
\det\!\big(rI-M_4(\lambda)\big)
=
\det
\begin{pmatrix}
r+1+\lambda & \lambda\\
1 & r+1
\end{pmatrix}
=
r^2+\lambda r+1,
\]
where all arithmetic is over characteristic two.

The constant mode is obtained by setting \(\lambda=1\). In this case
\[
M_4(1)=
\begin{pmatrix}
0 & 1\\
1 & 1
\end{pmatrix},
\]
which fixes the zero vector and cycles the three nonzero vectors of
\(\mathbb F_2^2\). Thus the constant sector contributes
\[
1^1\,3^1.
\]

For each irreducible factor \(f\mid \Phi_p(z)\) of degree \(d=\deg f\), the
corresponding nonconstant sector is two-dimensional over the finite field
\(\mathbb F_q\), where \(q=2^d\), and therefore contains \(q^2=2^{2d}\)
binary states. Let \(\lambda\in\mathbb F_q\) be a root of \(f\), and let
\(\tau_f\) denote the order of \(M_4(\lambda)\).

\begin{lemma}[Uniform nonzero period in a prime mode]
\label{lem:prime-mode-period}
Every nonzero vector in the \(f\)-sector has exact period \(\tau_f\).
\end{lemma}

\begin{proof}
The characteristic polynomial
\[
\chi_\lambda(r)=r^2+\lambda r+1
\]
is separable because \(\lambda\ne0\). If it splits over \(\mathbb F_q\), its
roots are \(\alpha\) and \(\alpha^{-1}\). The matrix is diagonalizable, the
two eigenvalues have the same multiplicative order, and this common order is
\(\tau_f\). Every nonzero vector, whether it lies on an eigenline or has two
nonzero eigencomponents, therefore has period \(\tau_f\).

If \(\chi_\lambda\) is irreducible, the two-dimensional sector can be
identified with \(\mathbb F_{q^2}\), under which \(M_4(\lambda)\) acts as
multiplication by a root \(\alpha\) of \(\chi_\lambda\). For every nonzero
\(v\),
\[
M_4(\lambda)^n v=v
\quad\Longleftrightarrow\quad
\alpha^n=1.
\]
Thus every nonzero vector again has period
\(\operatorname{ord}(\alpha)=\tau_f\).
\end{proof}

It follows that the sector signature is
\[
1^1\,\tau_f^{(2^{2d}-1)/\tau_f}.
\]
The full orbit signature is then assembled from the constant and nonconstant
sector signatures using the direct-product least-common-multiple rule: when
independent sector cycles of lengths \(a\) and \(b\) are combined, the product
decomposes into \(\gcd(a,b)\) cycles of length \(\operatorname{lcm}(a,b)\).
This is the same elementary cycle-product principle used in
Proposition~\ref{prop:product-shift}, now applied to the finite-field sector decomposition.

\begin{figure}[htbp]
\centering
\includegraphics[width=0.65\textwidth]{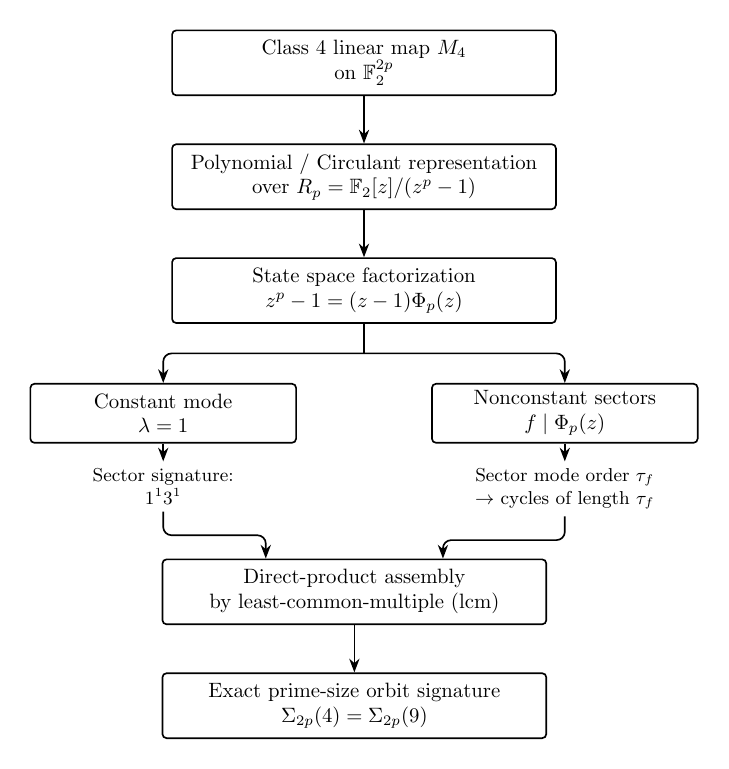}
\caption{Prime-mode reduction for the affine-conjugacy family \(\{4,9\}\).
Since \(T_9=H^{-1}T_4H\), it is enough to analyze the Class-\(4\) linear map.
For \(L=2p\) with \(p\) odd prime, the polynomial representation over
\(R_p=\mathbb F_2[z]/(z^p-1)\) separates the constant mode from the
nonconstant irreducible sectors. The sector orbit data are then assembled by
the direct-product least-common-multiple rule, yielding the same prime-size
orbit signature for Classes \(4\) and \(9\).}
\label{fig:prime-mode-reduction}
\end{figure}

Figure~\ref{fig:prime-mode-reduction} summarizes this reduction schematically,
and Table~\ref{tab:rich-pair-prime-modes} lists the resulting prime-sublattice
sector orders and assembled orbit signatures for \(p\le 17\).

\begin{table}[htbp]
\centering
\small
\begin{tabular}{c c c p{0.52\linewidth}}
\hline
\(p\) & \(L\) & sector orders \(\tau_f\) & signature\\
\hline
\(3\) & \(6\) & \(5\) &
\(\displaystyle \Sigma_{6}=1^{1}\,3^{1}\,5^{3}\,15^{3}\) \\

\(5\) & \(10\) & \(17\) &
\(\displaystyle \Sigma_{10}=1^{1}\,3^{1}\,17^{15}\,51^{15}\) \\

\(7\) & \(14\) & \(7,~9\) &
\(\displaystyle \Sigma_{14}=1^{1}\,3^{1}\,7^{9}\,9^{28}\,21^{9}\,63^{252}\) \\

\(11\) & \(22\) & \(1025\) &
\(\displaystyle \Sigma_{22}=1^{1}\,3^{1}\,1025^{1023}\,3075^{1023}\) \\

\(13\) & \(26\) & \(4097\) &
\(\displaystyle \Sigma_{26}=1^{1}\,3^{1}\,4097^{4095}\,12291^{4095}\) \\

\(17\) & \(34\) & \(255,~257\) &
\(\displaystyle \Sigma_{34}=1^{1}\,3^{1}\,255^{1028}\,257^{255}\,771^{255}\,65535^{262140}\)\\
\hline
\end{tabular}
\caption{Prime-sublattice mode orders and orbit signatures for the
affine-conjugacy family \(\{4,9\}\).}
\label{tab:rich-pair-prime-modes}
\end{table}


\subsection{Composite sublattice sizes: semisimple factors and repeated-factor extensions}
\label{sec:composite-rich-pair}

For the affine-conjugacy family \(\{4,9\}\), it is enough to analyze the
Class-\(4\) linear map over
\[
R_m=\mathbb F_2[z]/(z^m-1).
\]
Write \(m=2^s m_0\), with \(m_0\) odd. In characteristic two,
\[
z^m-1=(z^{m_0}-1)^{2^s}.
\]
If \(m\) is odd, \(z^m-1\) is square-free and the Chinese remainder theorem
reduces \(R_m\) to a product of finite fields. The orbit data can then be
assembled from finite-field sector orders by the same least-common-multiple
rule used in the prime cases. If \(m\) is even, repeated factors produce
nilpotent components. Their lifts can change cycle lengths by powers of two,
so finite-field multiplicative orders alone no longer determine the complete
cycle structure.

For every fixed \(m\), this is still a finite linear dynamical system and its
cycles can be determined algorithmically using matrix or module methods over
finite fields and finite commutative rings
\cite{hernandezToledo2005,xuZou2009,weiXuZou2016}. The limitation here is more
specific: we do not derive a compact combinatorial formula that is uniform in
arbitrary composite \(m\).

The repeated-factor structure nevertheless gives an exact recursion between
successive doubled sublattice sizes.

\begin{proposition}[Doubling embedding]
\label{prop:doubling-embedding}
Let \(A_m\colon R_m^2\to R_m^2\) denote multiplication by
\[
M_4(z)=
\begin{pmatrix}
1+z & z\\
1 & 1
\end{pmatrix}.
\]
For every \(m\ge1\), the map
\[
\iota_m\colon R_m^2\longrightarrow R_{2m}^2,
\qquad
\iota_m(v)=(z^m-1)v,
\]
is an injective intertwiner:
\[
A_{2m}\,\iota_m=\iota_m A_m.
\]
Consequently, the Class-\(4\) dynamics on a ring of \(L=2m\) sites occur as an
exact invariant subsystem of the Class-\(4\) dynamics on a ring of \(L=4m\)
sites. If \(N_p^{(4)}(L)\) denotes the number of length-\(p\) cycles, then
\[
N_p^{(4)}(4m)\ge N_p^{(4)}(2m)
\qquad\text{for every }p.
\]
The same inequality holds for Class \(9\) by affine conjugacy.
\end{proposition}

\begin{proof}
Over \(\mathbb F_2\),
\[
z^{2m}-1=(z^m-1)^2.
\]
Hence multiplication by \(z^m-1\) defines a well-defined map from \(R_m\) to
\(R_{2m}\). If \((z^m-1)v=0\) in \(R_{2m}\), then
\((z^m-1)^2\) divides \((z^m-1)v\) in \(\mathbb F_2[z]\), so \(z^m-1\)
divides \(v\); therefore the class of \(v\) in \(R_m\) is zero. Thus
\(\iota_m\) is injective. Since every entry of \(M_4(z)\) is a polynomial in
\(z\), multiplication by \(M_4(z)\) commutes with multiplication by
\(z^m-1\), which proves the intertwining identity. Exact periods are preserved: if
\(A_{2m}^q\iota_m(v)=\iota_m(v)\), then injectivity gives
\(A_m^qv=v\). Hence the image of every cycle is a cycle of the same
length in the doubled system.
\end{proof}

Equivalently, the doubled module fits into the exact sequence
\[
0\longrightarrow R_m^2
\xrightarrow{\ \iota_m\ }
R_{2m}^2
\longrightarrow R_m^2
\longrightarrow 0,
\]
where the last map is reduction modulo \(z^m-1\). The embedded copy explains
the exact nesting visible along the power-of-two examples. The additional
cycles are controlled by the generally non-split repeated-factor extension;
the proposition does not assume that all new states have one common period.

Table~\ref{tab:rich-pair-composite-examples} presents selected composite
signatures. They illustrate least-common-multiple assembly, repeated-factor
thickening, and the nesting proved above, rather than supplying a uniform
closed formula.

\begin{table}[htbp]
\centering
\scriptsize
\begin{tabular}{c c p{0.28\linewidth} p{0.46\linewidth}}
\hline
$m$ & $L=2m$ & Illustrative feature & $\Sigma_{2m}(4)=\Sigma_{2m}(9)$\\
\hline
$4$ & $8$ & First power-of-two composite; short repeated-factor thickening &
$\displaystyle 1^{1}\,3^{1}\,6^{2}\,12^{20}$\\[1mm]

$6$ & $12$ & Small even composite combining several lcm sectors &
$\displaystyle 1^{1}\,3^{1}\,5^{3}\,6^{2}\,10^{24}\,15^{3}\,30^{126}$\\[1mm]

$8$ & $16$ & Power-of-two sublattice; stronger repeated-factor thickening &
$\displaystyle 1^{1}\,3^{1}\,6^{2}\,12^{20}\,24^{2720}$\\[1mm]

$15$ & $30$ &
Odd composite with multiple prime factors; semisimple finite-field sector assembly &
$\displaystyle
\begin{aligned}
&1^{1}\,3^{1}\,5^{3}\,15^{1091}\,17^{3855}\\
&{}\times 51^{3855}\,85^{11565}\,255^{4205805}
\end{aligned}$\\[3mm]

$16$ & $32$ &
Large power-of-two sublattice; nested long-cycle sectors &
$\displaystyle
1^{1}\,3^{1}\,6^{2}\,12^{20}\,24^{2720}\,48^{89477120}$\\
\hline
\end{tabular}
\caption{Selected composite-sublattice signatures for the affine-conjugacy
family \(\{4,9\}\). These examples illustrate least-common-multiple assembly,
repeated-factor thickening, and the exact doubling nesting in the fixed-point/
M\"obius atlas. They are not a uniform closed-form counting formula.}
\label{tab:rich-pair-composite-examples}
\end{table}

From the permutation-unitary perspective, a uniform composite formula would
give closed quasienergy multiplicities for arbitrary even \(L\). The exact
conjugacy \(T_9=H^{-1}T_4H\) guarantees equality of these multiplicities for
the two classes, and Proposition~\ref{prop:doubling-embedding} gives a rigorous
recursive inclusion under \(L\mapsto2L\). Determining the new cycle sectors of
the repeated-factor extension in a form uniform in \(m\) is left open.


\section{Computational validation summary}
\label{sec:validation-summary}
The computations used three logically distinct validation layers. First, the
symbolic affine formulas were checked against both direct local brickwork
reconstruction from the zero configuration and the $L$ basis configurations,
and an independently assembled two-layer affine matrix, for all even
$L\le64$. Second, exact orbit signatures were generated by
fixed-point/M\"obius counting for all even $L\le50$. Third, exhaustive cycle
walking was used as an independent finite-state cross-check through
$L\le36$. Full details are given in Appendix~\ref{app:validation}.

\section{Conclusions and outlook}

In this work, we studied all 24 reversible two-bit local rules in the
same-rule brickwork construction. The local rules reduce to 10 symmetry
classes, and the finite-ring dynamics reduce further to five global orbit
families. Classes \(1\) and \(6\) generate the same identity map, while
Classes \(2\), \(3\) and \(10\) generate the same product-shift map. Class
\(8\) is a different global map, but it has the same cycle decomposition as
the product-shift family for every even lattice size. Classes \(4\) and \(9\)
are also different maps, but they are affinely conjugate for every even
\(L\). These results show that local symmetry equivalence, equality of global
maps, affine conjugacy and equality of orbit signatures are different
relations and should not be mixed.

Classes \(7\) and \(8\) give two simple examples of how an affine term changes
the global dynamics. The shear term of Class \(8\) has zero holonomy over
every closed base orbit. Therefore, it does not change the cycle counts
compared with the product shift. Class \(7\) has the same linear part and one
additional constant kick. When \(m=L/2\) is even, this kick can be removed by
a translation, and Class \(7\) is conjugate to Class \(8\). When \(m\) is
odd, the translation cannot close on the periodic ring. The first return then
complements the fibre and doubles the corresponding cycle lengths. This
parity dependence is an exact result and not a numerical finite-size
observation.

For Classes \(4\) and \(9\), the affine conjugacy guarantees the same orbit
signatures and the same permutation-unitary spectra for all even \(L\). For
odd prime \(m\), the dynamics can be decomposed into finite-field sectors and
the orbit signatures follow from the orders of these sectors. For composite
\(m\), repeated factors produce additional cycle sectors. The doubling
embedding shows that the complete dynamics at size \(m\) appears as an
invariant subsystem at size \(2m\). The cycle structure can be calculated for
every fixed \(m\), but we do not derive a simple formula which is valid for
arbitrary composite \(m\).

The finite reversible maps also define computational-basis-preserving
Clifford permutation circuits. Their orbit signatures therefore give exact
quasienergy multiplicities and finite-time traces. This result does not
determine eigenvectors, operator spreading or entanglement dynamics. The
natural extensions are the remaining composite counting problem, independent
rules in the two brickwork layers, and higher-state or larger-block reversible
rules. The special relation \(\AGL(2,2)\cong S_4\) does not hold for these
larger local spaces, and the same reduction cannot be used directly.

\section*{Data and code availability}
\addcontentsline{toc}{section}{Data and code availability}
Data is available upon reasonable request. All orbit signatures, validation results, and other numerical results reported in this work can be regenerated from the supplementary Julia source code provided in the ancillary files (\texttt{anc/}).
\appendix

\section{Derivation of the representative global affine maps}
\label{app:global_map_derivations}

This appendix records the coefficient substitutions leading to the global affine
maps in Proposition~\ref{prop:global-maps}.  Let the local affine rule be written
as
\[
g(a,b)=
\big(
\alpha a+\beta b+r,\,
\gamma a+\delta b+s
\big),
\qquad
\alpha,\beta,\gamma,\delta,r,s\in\mathbb F_2 .
\]
For \(L=2m\), write
\[
o_j=x_{2j-1},\qquad e_j=x_{2j},\qquad j=1,\ldots,m .
\]
After the even layer, the intermediate odd and even sublattice variables are
\[
u=\alpha o+\beta e+r\mathbf 1,\qquad
v=\gamma o+\delta e+s\mathbf 1 .
\]
The odd layer acts on the shifted pairs \((v_j,u_{j+1})\).  Using the cyclic-shift
operator \(C\) defined in the main text, the full brickwork update is therefore
\[
o'=\gamma C^{-1}v+\delta u+s\mathbf 1,
\qquad
e'=\alpha v+\beta Cu+r\mathbf 1 .
\]
Substituting the local coefficients of the ten representatives gives the
following table.  All vector and matrix operations are over \(\mathbb F_2\).

\begin{table}[htbp]
\centering
\small
\setlength{\tabcolsep}{4pt}
\begin{tabular}{c c c}
\toprule
\textbf{Class} & \(\boldsymbol{(\alpha,\beta,\gamma,\delta,r,s)}\) &
\textbf{Global map \(T(o,e)=(o',e')\)} \\
\midrule

1
& \((1,0,0,1,0,0)\)
& \((o,e)\) \\

2
& \((0,1,1,0,1,1)\)
& \((C^{-1}o,Ce)\) \\

3
& \((0,1,1,0,0,0)\)
& \((C^{-1}o,Ce)\) \\

4
& \((1,0,1,1,0,0)\)
& \(\big((I+C^{-1})o+C^{-1}e,\ o+e\big)\) \\

5
& \((1,0,0,1,0,1)\)
& \((o+\mathbf 1,e+\mathbf 1)\) \\

6
& \((1,0,0,1,1,1)\)
& \((o,e)\) \\

7
& \((1,1,1,0,0,1)\)
& \(\big(C^{-1}o,\ (I+C)o+Ce+\mathbf 1\big)\) \\

8
& \((1,1,1,0,0,0)\)
& \(\big(C^{-1}o,\ (I+C)o+Ce\big)\) \\

9
& \((1,1,0,1,0,1)\)
& \(\big(o+e+\mathbf 1,\ Co+(I+C)e+\mathbf 1\big)\) \\

10
& \((0,1,1,0,0,1)\)
& \((C^{-1}o,Ce)\) \\

\bottomrule
\end{tabular}
\caption{Coefficient substitutions for the ten representative local classes and the
corresponding finite-ring global affine maps.  Class~8 is worked out explicitly
in the proof of Proposition~\ref{prop:global-maps}; it is repeated here for
completeness.}
\label{tab:global_map_derivations}
\end{table}

\section{Computational validation protocol}
\label{app:validation}

This appendix records the exact finite-size validation procedure used for the
orbit atlas.  The algebraic fixed-point method is the finite-affine version of classical
linear sequential-network, finite dynamical-system, and algebraic CA cycle analysis
\cite{elspas1959,martinOdlyzkoWolfram1984,hernandezToledo2005,xuZou2009,weiXuZou2016}.

\subsection{Affine reconstruction from direct local brickwork}

For each local representative and each tested even $L$, the direct local
brickwork update was evaluated on the zero configuration and the $L$ basis
configurations:
\[
0,\quad e_1,\quad e_2,\quad \dots,\quad e_L.
\]
Since the global map is affine,
\[
T(x)=Mx+d,
\]
these evaluations determine the entire affine map:
\[
d=T(0),
\]
and the $i$-th column of $M$ is
\[
M_i=T(e_i)+T(0).
\]
The reconstructed affine map was compared with the symbolic block formula for
all ten representatives. Independently, the local affine matrix and translation
were assembled into the block-diagonal even layer; conjugation by the one-site
shift produced the shifted odd layer, and the two layers were composed. This
second finite-matrix construction was also compared with the symbolic block
formula.

Both local-to-symbolic affine checks were performed for all even
\[
L\le 64.
\]

\subsection{Fixed-point/M\"obius cycle counting}

For an affine map
\[
T(x)=Mx+d
\]
over $\mathbb F_2^L$, the $r$-th iterate has the form
\[
T^r(x)=M^r x+d^{(r)},
\]
where
\[
d^{(r)}=(I+M+\cdots+M^{r-1})d.
\]
A point is fixed by $T^r$ exactly when
\[
(M^r-I)x=d^{(r)}.
\]
Thus
\[
F(r)=\#\operatorname{Fix}(T^r)
\]
is zero if this linear system is inconsistent, and otherwise
\[
F(r)=2^{\dim\ker(M^r-I)}.
\]

The order of the affine map determines the divisors at which fixed points must
be counted. For Classes~$1,2,3,5,6,7,8,10$, this order follows directly from
the solved-family formulas. For Class~$4$, write the linear map over
$R_m=\mathbb F_2[z]/(z^m-1)$ as $M_4(z)$. The vectors
\[
v=\binom{1}{0},
\qquad
M_4(z)v=\binom{1+z}{1}
\]
form an $R_m$-basis because the determinant of the matrix with these columns is
one. If $M_4(z)^n v=v$, then $M_4(z)^n$ also fixes $M_4(z)v$; it therefore fixes
an $R_m$-basis and equals the identity. Hence the period of $v$ is the full
matrix order. Class~$9$ has the same order by the affine conjugacy in
Theorem~\ref{thm:class49-conjugacy}; the implementation calculates the
corresponding packed-state period separately.

The number of points of exact period $n$ is obtained by M\"obius inversion \cite{stanley2011}:
\[
P(n)=\sum_{r\mid n}\mu\!\left(\frac{n}{r}\right)F(r).
\]
The number of cycles of exact length $n$ is then
\[
N_n=\frac{P(n)}{n}.
\]

This method was used to compute exact orbit signatures for all ten classes and
all even
\[
L\le 50.
\]

\subsection{Exhaustive cycle-walking cross-check}

As an independent finite-state check, direct exhaustive cycle walking was
performed through all configurations for the seven nontrivial representative
classes \(2,3,4,7,8,9,10\) through
\[
L\le 36.
\]
The complete $L=36$ output is from the earlier exhaustive campaign.  A
subsequent clean rerun reproduced every overlapping signature through
$L\le34$ exactly, while the archived $L=36$ signatures agree with the exact
fixed-point/M\"obius results.
The trivial identity and full-complement classes were inserted by their exact
closed forms:
\[
\Sigma_L(1)=\Sigma_L(6)=1^{2^L},
\qquad
\Sigma_L(5)=2^{2^{L-1}}.
\]
For every checked size and class, the exhaustive cycle-walking signature agreed
with the fixed-point/M\"obius signature.

\subsection{Summary of validation ranges}

The summary of the validation ranges is given in Table~\ref{tab:validation-ranges}.

\begin{table}[!htbt]
\centering
\begin{tabular}{l c}
\hline
Validation layer & Verified range\\
\hline
Direct local brickwork reconstruction vs symbolic affine maps & even $L\le 64$\\
Fixed-point/M\"obius exact cycle signatures & even $L\le 50$\\
Solved-family formula checks & even $L\le 50$\\
Class $4/9$ affine-conjugacy checks & even $L\le 50$\\
Exhaustive cycle walking vs M\"obius signatures & even $L\le 36$\\
\hline
\end{tabular}
\caption{Computational validation ranges.  These cutoffs are computational reporting choices, not mathematical thresholds.}
\label{tab:validation-ranges}
\end{table}

\section{Complete local reversible rule table}
\label{app:complete-local-rule-table}

This appendix lists all 24 reversible two-bit local rules.  We write
\[
A=00,\qquad B=01,\qquad C=10,\qquad D=11.
\]
Cycle notation is used for the induced permutation of $\{A,B,C,D\}$.
The truth-table column gives the four outputs in the input order
\[
00,\ 01,\ 10,\ 11.
\]
Every rule is uniquely affine over $\mathbb F_2^2$,
\[
(a,b)^T\longmapsto M(a,b)^T+c,
\qquad
M\in GL(2,2),\quad c\in\mathbb F_2^2.
\]
The class label is the local symmetry class under conjugation by reflection
$S=(BC)$ and bit-complement $F=(AD)(BC)$.

\begin{table}[!htbt]
\centering
\scriptsize
\begin{tabular}{r r c c l}
\hline
Rule & Class & Permutation & Truth table & Local affine form\\
\hline
1 & 1 & $()$ & $00,01,10,11$ & $(a,b)$\\
2 & 2 & $(AD)$ & $11,01,10,00$ & $(b+1,a+1)$\\
3 & 3 & $(BC)$ & $00,10,01,11$ & $(b,a)$\\
4 & 4 & $(AB)$ & $01,00,10,11$ & $(a,a+b+1)$\\
5 & 4 & $(AC)$ & $10,01,00,11$ & $(a+b+1,b)$\\
6 & 4 & $(BD)$ & $00,11,10,01$ & $(a+b,b)$\\
7 & 4 & $(CD)$ & $00,01,11,10$ & $(a,a+b)$\\
8 & 5 & $(AB)(CD)$ & $01,00,11,10$ & $(a,b+1)$\\
9 & 5 & $(AC)(BD)$ & $10,11,00,01$ & $(a+1,b)$\\
10 & 6 & $(AD)(BC)$ & $11,10,01,00$ & $(a+1,b+1)$\\
11 & 7 & $(ABD)$ & $01,11,10,00$ & $(a+b,a+1)$\\
12 & 7 & $(ACD)$ & $10,01,11,00$ & $(b+1,a+b)$\\
13 & 7 & $(ADB)$ & $11,00,10,01$ & $(b+1,a+b+1)$\\
14 & 7 & $(ADC)$ & $11,01,00,10$ & $(a+b+1,a+1)$\\
15 & 8 & $(ABC)$ & $01,10,00,11$ & $(b,a+b+1)$\\
16 & 8 & $(ACB)$ & $10,00,01,11$ & $(a+b+1,a)$\\
17 & 8 & $(BCD)$ & $00,10,11,01$ & $(a+b,a)$\\
18 & 8 & $(BDC)$ & $00,11,01,10$ & $(b,a+b)$\\
19 & 9 & $(ABCD)$ & $01,10,11,00$ & $(a+b,b+1)$\\
20 & 9 & $(ACBD)$ & $10,11,01,00$ & $(a+1,a+b)$\\
21 & 9 & $(ADBC)$ & $11,10,00,01$ & $(a+1,a+b+1)$\\
22 & 9 & $(ADCB)$ & $11,00,01,10$ & $(a+b+1,b+1)$\\
23 & 10 & $(ABDC)$ & $01,11,00,10$ & $(b,a+1)$\\
24 & 10 & $(ACDB)$ & $10,00,11,01$ & $(b+1,a)$\\
\hline
\end{tabular}
\caption{All 24 reversible two-bit local rules.  The truth table is ordered by inputs $00,01,10,11$.}
\label{tab:all-24-local-rules}
\end{table}

The corresponding local symmetry orbits are
\[
\begin{aligned}
\mathcal C_1&=\{()\},\\
\mathcal C_2&=\{(AD)\},\\
\mathcal C_3&=\{(BC)\},\\
\mathcal C_4&=\{(AB),(AC),(BD),(CD)\},\\
\mathcal C_5&=\{(AB)(CD),(AC)(BD)\},\\
\mathcal C_6&=\{(AD)(BC)\},\\
\mathcal C_7&=\{(ABD),(ACD),(ADB),(ADC)\},\\
\mathcal C_8&=\{(ABC),(ACB),(BCD),(BDC)\},\\
\mathcal C_9&=\{(ABCD),(ACBD),(ADBC),(ADCB)\},\\
\mathcal C_{10}&=\{(ABDC),(ACDB)\}.
\end{aligned}
\]
Their sizes are
\[
1+1+1+4+2+1+4+4+4+2=24,
\]
so the ten symmetry classes exhaust the full reversible two-bit local universe.

\section{Selected orbit-signature benchmarks}

Table~\ref{tab:selected-small-size-atlas} gives a compact excerpt of the
finite-size orbit atlas. The listed sizes were chosen to illustrate the main
global mechanisms with minimal overhead. The cases \(L=4\) and \(L=6\)
are the smallest nontrivial rings for even and odd sublattice lengths
\(m=L/2\), respectively, and provide a complete sanity check across all ten
representative classes. The cases \(L=8\) and \(L=10\) make the Class-7
parity split explicit: for even \(m\), Class 7 has the same signature as the
shift/shear family, whereas for odd \(m\) its cycles are doubled. The case
\(L=12\) is included as the first small mixed composite example where several
least-common-multiple sectors already appear. Together these entries display
the global-family organization
\[
\{1,6\},\qquad
\{5\},\qquad
\{2,3,8,10\},\qquad
\{7\},\qquad
\{4,9\},
\]
while avoiding a long validation-data appendix. The full orbit atlas through
the validation range reported in Table~\ref{tab:validation-ranges} can be
regenerated from the supplementary Julia source code.

\begin{table}[htbp]
\centering
\scriptsize
\caption{Selected small-size orbit-signature benchmarks for \(L=4,6,8,10,12\).
These sizes illustrate the minimal even/odd sublattice cases, the Class-7
parity split, and the first small composite least-common-multiple sectors.
The full atlas can be regenerated from the supplementary Julia source code.}
\label{tab:selected-small-size-atlas}
\resizebox{\textwidth}{!}{%
\begin{tabular}{c l l l l l}
\toprule
Class & \(L=4\) & \(L=6\) & \(L=8\) & \(L=10\) & \(L=12\) \\
\midrule
1 &
\(1^{16}\) &
\(1^{64}\) &
\(1^{256}\) &
\(1^{1024}\) &
\(1^{4096}\) \\

2 &
\(1^{4}\,2^{6}\) &
\(1^{4}\,3^{20}\) &
\(1^{4}\,2^{6}\,4^{60}\) &
\(1^{4}\,5^{204}\) &
\(1^{4}\,2^{6}\,3^{20}\,6^{670}\) \\

3 &
\(1^{4}\,2^{6}\) &
\(1^{4}\,3^{20}\) &
\(1^{4}\,2^{6}\,4^{60}\) &
\(1^{4}\,5^{204}\) &
\(1^{4}\,2^{6}\,3^{20}\,6^{670}\) \\

4 &
\(1^{1}\,3^{1}\,6^{2}\) &
\(1^{1}\,3^{1}\,5^{3}\,15^{3}\) &
\(1^{1}\,3^{1}\,6^{2}\,12^{20}\) &
\(1^{1}\,3^{1}\,17^{15}\,51^{15}\) &
\(1^{1}\,3^{1}\,5^{3}\,6^{2}\,10^{24}\,15^{3}\,30^{126}\) \\

5 &
\(2^{8}\) &
\(2^{32}\) &
\(2^{128}\) &
\(2^{512}\) &
\(2^{2048}\) \\

6 &
\(1^{16}\) &
\(1^{64}\) &
\(1^{256}\) &
\(1^{1024}\) &
\(1^{4096}\) \\

7 &
\(1^{4}\,2^{6}\) &
\(2^{2}\,6^{10}\) &
\(1^{4}\,2^{6}\,4^{60}\) &
\(2^{2}\,10^{102}\) &
\(1^{4}\,2^{6}\,3^{20}\,6^{670}\) \\

8 &
\(1^{4}\,2^{6}\) &
\(1^{4}\,3^{20}\) &
\(1^{4}\,2^{6}\,4^{60}\) &
\(1^{4}\,5^{204}\) &
\(1^{4}\,2^{6}\,3^{20}\,6^{670}\) \\

9 &
\(1^{1}\,3^{1}\,6^{2}\) &
\(1^{1}\,3^{1}\,5^{3}\,15^{3}\) &
\(1^{1}\,3^{1}\,6^{2}\,12^{20}\) &
\(1^{1}\,3^{1}\,17^{15}\,51^{15}\) &
\(1^{1}\,3^{1}\,5^{3}\,6^{2}\,10^{24}\,15^{3}\,30^{126}\) \\

10 &
\(1^{4}\,2^{6}\) &
\(1^{4}\,3^{20}\) &
\(1^{4}\,2^{6}\,4^{60}\) &
\(1^{4}\,5^{204}\) &
\(1^{4}\,2^{6}\,3^{20}\,6^{670}\) \\
\bottomrule
\end{tabular}%
}
\end{table}

\end{document}